\RequirePackage{fix-cm}
\documentclass[%
 preprint,
 amsmath,amssymb,
 aps, physrev,
]{revtex4-2}

\usepackage{graphicx}
\usepackage{dcolumn}
\usepackage{bm}

\usepackage[utf8]{inputenc}
\usepackage[T1]{fontenc}
\usepackage{mathptmx}
\usepackage{etoolbox}
\usepackage{comment}
\usepackage{amsmath}
\usepackage{setspace}
\usepackage{array}
\usepackage{booktabs}
\usepackage{amsbsy} 
\usepackage{amsthm} 
\usepackage{mathptmx}   
\usepackage{float}
\usepackage{soul}
\usepackage[colorlinks=true,linkcolor=blue,citecolor=blue,allcolors=blue]{hyperref}
\usepackage[dvipsnames,svgnames,x11names]{xcolor}
\begin{document}

\title{\textbf{Strong wave–droplet coupling in microchannel acoustofluidics: A theoretical approach for effective migration of large high-contrast droplets}}


\author{Vinoth Kumar Chandrasekar}
\author{Vikash Kumar}
\author{Karthick Subramani}
\email{karthick@iiitdm.ac.in}

\affiliation{ 
Department of Mechanical Engineering, Indian Institute of Information Technology, Design and Manufacturing, Kancheepuram, Chennai-600127, India
}%

\date{\today}

\begin{abstract}
 Acoustofluidic droplet migration is conventionally modeled, or simply assumed, to be one-way coupled: a fixed first-order acoustic field dictates the droplet's motion, while the influence of the droplet's migration on the field is neglected and remains largely unexplored. In this theoretical study, we show that this one-way (weak) coupling assumption breaks down once the product of droplet size and acoustic contrast becomes significant, a condition characterized by a dimensionless coupling number, $\Gamma$. In this strong-coupling regime $(\Gamma\gtrsim 1)$, the droplet's own displacement continuously detunes the system from resonance, collapsing the first-order acoustic field that drives it. Consequently, excitation at a fixed frequency progressively loses its efficacy and becomes ineffective for sorting large, high-contrast droplets. We demonstrate that frequency hopping enables effective transport of such droplets. Finally, we propose a simple algebraic equation that predicts the droplet-induced resonance shift, together with the upper and lower frequency bounds between which the excitation must hop to achieve effective migration or sorting.   
 \end{abstract}
\maketitle
\section{Introduction}
Acoustofluidics, which exploits the fundamental interactions between acoustic waves and fluid media \cite{RevModPhys.83.647,10.1039/c2lc21068a,10.1039/b601326k,Ozcelik2018}, has found widespread applications in particle/cell sorting \cite{Petersson2007Jul,10.1039/b915113c,Ding2014,Wu2019}, biomedical diagnostics \cite{Augustsson2012Sep,Li2015,Wu2017,Rufo2022}, and microscale patterning and assembly \cite{10.1039/b910595f,Ding2012,Melde2016} owing to its inherent biocompatibility, scalability, and non-invasive nature. In particular, droplet acoustofluidics driven by surface acoustic waves (SAWs) \cite{10.1039/b906819h,10.1039/c4lc00588k,10.1039/c3lc50361e} or bulk acoustic waves (BAWs) \cite{10.1039/c5lc00083a,10.1021/acs.analchem.5b02746} provides precise spatial control of
droplets \cite{10.1063/5.0261531,10.1063/5.0279907} and thereby supports droplet-based single-cell
analysis, drug delivery, tissue engineering, and chemical synthesis \cite{10.1039/b715524g,10.1039/c2lc21147e,10.1021/acs.chemrev.6b00848}. For practical particle or droplet manipulation, acoustofluidic devices must operate at the resonance of the fluid-filled cavity, where the acoustic energy density, and hence the radiation force, is maximal \cite{10.1039/c1lc20770a,10.1039/b920376a}; even a modest shift of the resonance frequency away from the driving frequency removes most of the force available for transport \cite{10.1039/c1lc20637k}.

The theoretical foundation of acoustofluidics has evolved remarkably over the past century, starting from early works by Faraday \cite{10.1098/rstl.1831.0018}, Rayleigh \cite{10.1098/rstl.1884.0002}, King \cite{10.1098/rspa.1934.0215}, and Yosioka and Kawasima \cite{Yosioka1955AcousticRP}, which laid the groundwork for understanding sound-matter interactions. Later, Gor’kov \cite{1962SPhD....6..773G} established a rigorous theoretical framework describing the radiation forces acting on small spherical particles ($r \ll \lambda$) in standing acoustic waves, paving the way for particle trapping \cite{10.1039/c2lc40697g}, focusing \cite{10.1039/c4lc00456f}, and separation \cite{10.1021/acs.analchem.5b02746}. In conventional droplet acoustofluidics, Gor’kov’s acoustic radiation theory is routinely applied to predict droplet migration \cite{10.1039/c5lc00083a,Faridi2017,https://doi.org/10.1002/smll.202103848,10.1063/5.0261531}. This approximation holds well for small droplets ($r \ll \lambda$), where high interfacial tension resists acoustic deformation and enforces rigid-sphere behavior. Despite significant advances in acoustofluidics, the traditional paradigm still assumes one-way coupling, in which the acoustic field drives the droplet but the droplet's back-action on the wave field and the cavity resonance is neglected, leaving the strong bidirectional coupling between the two largely unexplored.  

A substantial body of work \cite{LESSER197413,10.1119/1.1987628,10.1121/1.389037,10.1121/1.397891,10.1121/1.2982422} has examined how the introduction of static solid inclusions modifies the resonance frequency of acoustic cavities, in rectangular \cite{10.1121/1.388043}, cylindrical \cite{10.1121/1.398916} and spherical \cite{ 10.1121/1.402018} geometries. These studies established that the resulting frequency shift depends not only on the inclusion volume, but also on particle shape, position, and orientation relative to the standing wave \cite{10.1121/1.388236,10.1119/1.14624}. Because the inclusion is held fixed,  the above analyses say nothing about how a particle migrates through the acoustic field or how long it takes to reach a node or antinode. Kwiatkowski et al. \cite{10.1121/1.423080} constitute a notable exception, demonstrating real-time particle resonance coupling; their treatment, however, remains confined to small rigid particles within the Rayleigh limit.  

Thirisangu et al. \cite{10.1063/5.0266640} from our group recently developed a unified Eulerian framework in which the fast acoustic field is coupled bidirectionally to the slow hydrodynamics, capturing droplet migration, deformation, and splitting both within and beyond the Rayleigh limit without invoking the rigid-sphere approximation. That work, however, focused on the interfacial response and left unexplored how continuous droplet migration reshapes the background wave field and detunes the cavity resonance. 

  In this work, we investigate how droplet migration reshapes the background acoustic field by solving the fast-time (acoustic) and slow-time (hydrodynamic) equations simultaneously (i.e., two-way coupling between the droplet and the field). We show that droplet migration, particularly that of large droplets with high acoustic contrast, de-tunes the cavity from its resonance condition as the droplet travels from the pressure antinode to the node. A direct and counterintuitive consequence is that such droplets migrate significantly slower (by more than an order of magnitude) than small ones for a comparable initial energy density. This runs contrary to the expectation from Gor'kov theory that migration speed increases with droplet size. The slowdown arises because the droplets' own migration collapses the acoustic energy density that drives it. We then quantify how droplet size, position, acoustic contrast, and channel height govern the resonance shift, and from these results we construct a simple algebraic model that estimates the shift as the droplet migrates toward the node, together with a coupling number that marks the onset of
strong coupling. Finally, to effectively migrate and sort large, high-contrast droplets, we adopt a frequency-hopping actuation strategy \cite{10.1063/5.0100386} that requires no feedback sensing and maintains acoustic resonance throughout the traverse, with the frequency-hopping range obtained directly from this model.  

\section{GOVERNING PHYSICS}
The behavior of an inhomogeneous, immiscible fluid subjected to acoustic fields is governed by four fundamental equations: mass continuity, momentum balance, phase advection, and thermodynamic pressure–density relations \cite{landau1987fluid}.
\begin{subequations}
\label{Eq 1}
\begin{equation}
\label{Eq 1a}
    \partial_t \rho + \boldsymbol{\nabla} \cdot (\rho \textbf{\emph{v}}) = 0,
\end{equation}
\begin{equation}
\label{Eq 1b}
    \rho [\partial_t \textbf{\emph{v}} + (\textbf{\emph{v}} \cdot \boldsymbol{\nabla})\textbf{\emph{v}}] = -\boldsymbol{\nabla} p + \mu \nabla^2 \textbf{\emph{v}} + \beta \mu \boldsymbol{\nabla} (\boldsymbol{\nabla} \cdot \textbf{\emph{v}}) + \rho \textbf{\emph{g}} + \boldsymbol{f_\sigma},
\end{equation}
\begin{equation}
\label{Eq 1c}
    \partial_t \phi + \textbf{\emph{v}} \cdot \boldsymbol{\nabla} \phi = 0,
\end{equation}
\begin{equation}
\label{Eq 1d}
    \frac{d\rho}{dt} = \frac{1}{C^2} \frac{dp}{dt},
\end{equation}
\end{subequations}
where $p$ represents the pressure, $\rho$ indicates the density, $\boldsymbol{v}$ refers the velocity, $\mu$ is the dynamic viscosity, $\phi$ is the phase fraction ($\phi$ = -1 for continuous medium and $\phi$ = 1 for dispersed), $\xi$ indicates the bulk viscosity, $\beta = (\xi / \mu)+(1/3)$, $C$ represents the adiabatic local speed of sound ($C^2 = (\partial p / \partial \rho)|_S$) and $\frac{d}{dt}$ indicates the material derivative. The interfacial force density is taken as $f_{\sigma}=\sigma \kappa\delta_{s}n$, where $\sigma$ refers to interfacial tension, $\kappa$ indicates curvature, $\delta_{s}$ represents surface Dirac delta function which is non-zero only at the interface, and $n$ indicates interface unit normal vector. 

In microchannel acoustofluidic systems, high-frequency acoustic oscillations ($t_{f} \sim 1/\omega \sim 0.1\,\mu\text{s}$) drive slow-time ($t ( 1\,\text{ms})\gg t_{f} $) hydrodynamic transport phenomena, such as acoustic streaming, relocation and particle migration. Classic perturbation theory \cite{Eckart1948} provides the theoretical framework to resolve these multiscale physics by decomposing each field ($g$) into a slow-timescale component ($g_s$) and a fast harmonic fluctuation ($g_f$), as follows, 
\begin{gather}
g = g_s(\boldsymbol{r}, t) + g_f(\boldsymbol{r}, t)e^{-i\omega t_{f}},\tag{2}\label{1}
\end{gather}
The fast- and slow-time field equations for inhomogeneous fluids in a microchannel under an acoustic standing wave were derived from first principles in previous work \cite[Appendices B and C]{10.1063/5.0266640}. For completeness, this formulation is briefly recapitulated in the following subsections. 
\subsection{Fast time acoustic wave equations}
The first-order fast-time dynamics are obtained by substituting Eq.~(\ref{1}) into Eqs.~(\ref{Eq 1a})--(\ref{Eq 1d}) and truncating the perturbation expansion at first order. The resulting fields, expressed in the frequency domain, read \cite{10.1063/5.0266640},
\begin{subequations}
\begin{gather}
    -i\omega\rho_f =- \boldsymbol{\nabla}\cdot (\rho_s \boldsymbol{v_f}),\tag{3a} \label{eq:3a} \\
    -i\omega\rho_s \boldsymbol{v_f} = -\boldsymbol{\nabla} p_f + \mu \nabla^2 \boldsymbol{v_f} + \beta\mu \boldsymbol{\nabla} (\boldsymbol{\nabla} \cdot \boldsymbol{v_f}),\tag{3b} \label{eq:3b} \\
    -i\omega\phi_f + \boldsymbol{v_f} \cdot \boldsymbol{\nabla} \phi_s = 0,\tag{3c} \label{eq:3c} \\
    -i\omega\rho_s \kappa_s p_f = -i\omega\rho_f + \boldsymbol{v_f} \cdot \boldsymbol{\nabla} \rho_s.\tag{3d} \label{eq:3d}
\end{gather}
\end{subequations}
 where $\kappa_s=1/\rho_s C_s^2$ is the compressibility and $\omega$ is the angular frequency. Note: the phase advection equation [Eq.~(\ref{eq:3c})] does not contribute to the first-order fields; its purpose is to ensure completeness of the formulation. Since the first-order acoustic fields oscillate harmonically, their time average over one oscillation period is identically zero. Therefore, the linear first-order terms in Eqs.~(\ref{eq:3a})--(\ref{eq:3d}) produce no net fluid motion. Consequently, the bulk fluid transport is entirely governed by second-order nonlinear terms operating on the slow timescale.
\subsection{Slow time hydrodynamic equations}
The second-order slow-time fields are obtained by substituting Eq.~(\ref{1}) into Eqs.~(\ref{Eq 1a})--(\ref{Eq 1d}) and
truncating the perturbation expansion at second order. Time-averaging over one acoustic oscillation period eliminates the
linear first-order terms, whereas the time-averaged product of two first-order terms is non-zero, yielding the governing
equations for slow-timescale transport \cite{10.1063/5.0266640}, in which gravity is neglected to isolate the acoustic
migration,
\begin{subequations}
\begin{gather}
    \boldsymbol{\nabla} \cdot \langle \boldsymbol{v_s} \rangle = 0, \tag{4a}\label{eq:4a} \\
    -\boldsymbol{\nabla} \cdot \langle \rho_s \boldsymbol{v_f} \boldsymbol{v_f} \rangle  - \boldsymbol{\nabla} \langle p_s \rangle + \mu \nabla^2 \langle \boldsymbol{v_s} \rangle + \boldsymbol{f_\sigma }= 0,\tag{4b} \label{eq:4b} \\
    \langle \partial_t \phi_s \rangle + \langle \boldsymbol{v_s} \cdot \boldsymbol{\nabla} \phi_s \rangle = 0,\tag{4c} \label{eq:4c}
\end{gather}
\end{subequations}
 where $\langle \dots \rangle$ represents the time average over one complete cycle. In Eq.~(\ref{eq:4b}), the divergence of the Reynolds stress tensor term, $-\boldsymbol{\nabla} \cdot \langle \rho_s \boldsymbol{v}_f \boldsymbol{v}_f \rangle$, acts as a nonlinear advective body force that drives the overall hydrodynamic response, specifically acoustic streaming, relocation, and droplet migration.
\begin{gather}
\boldsymbol{f}_{\text{ac}} = -\boldsymbol{\nabla} \cdot \langle \rho_s \boldsymbol{v_f} \otimes \boldsymbol{v_f} \rangle. \tag{5}\label{rst}
\end{gather}
This equation [Eq.~(\ref{rst})] dictates the slow-timescale droplet dynamics and is employed as acoustic body force ($f_{\text{ac}})$ in all droplet migration simulations presented here. Furthermore, the interfacial tension force is deliberately made to dominate the acoustic force ($f_{\text{ac}} < f_\sigma$) so that droplet deformation remains negligible and the focus stays strictly on migration. When the two are comparable  ($f_{\text{ac}} \approx f_\sigma$), by contrast, droplets deform and split while migrating, as established in earlier work \cite{10.1063/5.0266640}. 
\subsection{Simplified acoustic body force}
The divergence of the Reynolds stress tensor in Eq.~(\ref{rst}) intrinsically lumps together several coupled effects acoustic streaming, relocation, and radiation pressure, which makes the contribution of any individual mechanism hard to isolate. To clarify what actually drives droplet migration, an approximate relocation body force ($f_{\text{ac1}})$ can be extracted from Eq.~(\ref{rst}) for a standing half-wave field, with $p_f = p_a \sin(kx)$ and $\boldsymbol{v_f} = \frac{p_a}{i\rho_s c_s} \cos(kx)$, as follows \cite{10.1063/5.0266640},
\begin{gather}
\boldsymbol{f}_{\text{ac1}} = -2kE_{ac} \sin(2kx)\hat{Z}e_x.\tag{6}\label{rs4}
\end{gather}
where $k =\frac {2\pi}{\lambda}$ denotes the wavenumber, $\lambda$ is the wavelength, $E_{ac} = \frac {p_a^2}{4\rho_{avg} C_{avg}^2}$ represents the acoustic energy density, in which $p_{a}$ is the acoustic pressure amplitude, $Z = \rho C$ is the acoustic impedance, and $\hat{Z} = \frac{Z}{Z_{avg}}$ is the normalized impedance, $e_x$ is the unit vector in the $x$-direction. Note: this equation [Eq.~(\ref{rs4})] is not used in any numerical analysis here; it is included solely to illustrate the key parameter dependencies. 
\subsection{Gor'kov equation for acoustic body force}
In conventional acoustofluidics, small droplet migration is typically described by Gor'kov theory. According to this formulation, the acoustic radiation force acting on small spherical particles/ droplet within the Rayleigh limit subjected to standing waves in x-direction is expressed as \cite{1962SPhD....6..773G},
\begin{gather}
F_{ac} = 4\pi k r^3 \varphi E_{ac} \sin(2kx)e_x.\tag{7}\label{rs5}
\end{gather}
where $r$ is the droplet radius, $\varphi=\frac{1}{3} \left( \frac{5\tilde{\rho} - 2}{2\tilde{\rho} + 1} - \frac{1}{\tilde{\rho}\tilde{c}^2} \right)$ is the contrast factor. Here, $\tilde{\rho}$ denotes the density ratio of the droplet to that of the continuous medium, while $\tilde{c}$ denotes the corresponding ratio of the speed of sound within the droplet relative to that in the continuous medium. However, in this framework, the acoustic force ($F_{ac}$) acting on droplets is expressed in a Lagrangian form, making it incompatible with the Navier--Stokes equations and thereby failing to capture the droplet dynamics. The above expression [Eq. (\ref{rs5})] is presented alongside the present framework strictly for comparative purposes to highlight the extended applicability of our framework. 
\section{NUMERICAL Method}
\label{sec:numerical}
\begin{figure}
  \centering
  \includegraphics{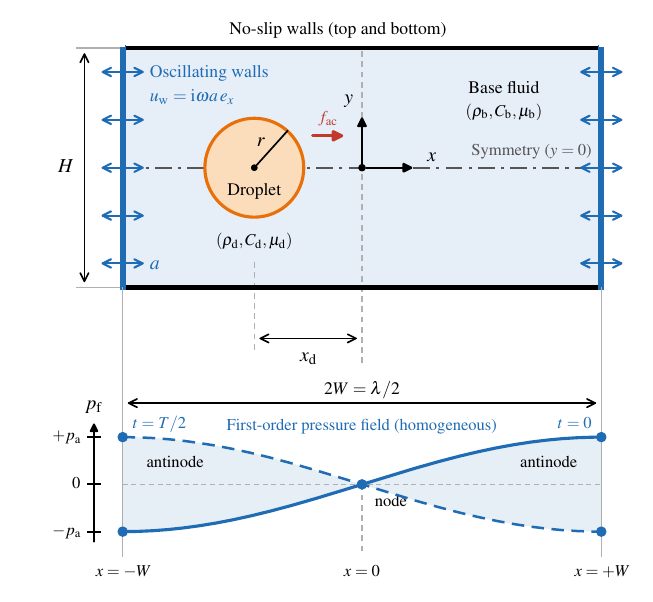}
  \caption{\label{domain}%
  Schematic of the two-dimensional microchannel of width $2W$ and height $H$ under a standing acoustic half-wave.
Upper panel: computational domain. Rigid no-slip walls (black) bound the channel vertically, while the lateral walls (blue)
are harmonically actuated with a constant displacement amplitude $a$, giving the velocity boundary condition
$u_{\mathrm{w}}=\mathrm{i}\omega a\,e_x$; the plane $y=0$ is a plane of symmetry. A droplet of radius $r$ and properties
$(\rho_{\mathrm{d}},C_{\mathrm{d}},\mu_{\mathrm{d}})$, initially centered at a distance $x_{\mathrm{d}}$ from the node in a base
fluid $(\rho_{\mathrm{b}},C_{\mathrm{b}},\mu_{\mathrm{b}})$, migrates toward the node under the acoustic force
$f_{\mathrm{ac}}$. Lower panel: illustrative first-order pressure field of the homogeneous channel, at two instants separated by $T/2$, with pressure antinodes at the
lateral walls ($x=\pm W$) and a node at the channel center ($x=0$), $2W=\lambda/2$.}
\end{figure}

The microchannel is modeled as a two-dimensional rectangular domain of width
$2W = 380\,\mu\mathrm{m}$ and height $H = 160\,\mu\mathrm{m}$, as shown in
Fig.~\ref{domain}. A single droplet of radius $r$ is placed in the base fluid
at a distance $x_{\mathrm{d}}$ from the pressure node, where $x_{\mathrm{d}}$
denotes the position of the droplet centre, measured from the node at all
times. The top and bottom walls (black) are rigid and satisfy the no-slip
condition. A standing acoustic half-wave along the $x$-direction, with
$2W=\lambda/2$, is generated by actuating the two lateral walls (blue,
$x=\pm W$) with the time-harmonic velocity boundary condition
$u_{\mathrm{w}} = \mathrm{i}\omega a\,e_x$ (time dependence
$e^{-\mathrm{i}\omega t}$), where $a$ is the wall displacement amplitude, $e_x$
is the unit vector along the $x$-direction, and $\omega = 2\pi f_{01}$. Here
$f_{01}$ is the resonance frequency of the fundamental half-wave mode,
determined for the droplet at its initial position. This produces a pressure
node at the channel centerline ($x=0$) and pressure antinodes at the lateral
walls. Because the configuration is symmetric about the channel midline
($y=0$), a symmetry condition is imposed there and only half of the physical
domain is simulated, which reduces the computational cost. The droplet and the
surrounding fluid are immiscible with distinct material properties, so the
system is treated as a two-phase flow. The properties of the individual fluids
are listed in Table~\ref{table1}, and the combinations considered are given in
Table~\ref{table2}. For the DI water--glycerol (50\% v/v) droplet in silicone
oil, the interfacial tension is taken as $\sigma = 35.7~\,\mathrm{mN/m}$
\cite{10.1039/c6lc01384h}. For the DI water--cyclohexanol system, an effective
value of $\sigma = 20~\,\mathrm{mN/m}$ is used instead of the physical value of
$4.17~\,\mathrm{mN/m}$ \cite{10.1021/acs.jced.6b00703} to suppress droplet
deformation during migration. For uniformity, the viscosities of silicone oil ($\mu = 95.5~\mathrm{mPa\,s}$) and DI water--glycerol (50\%~v/v; $\mu = 6.0~\mathrm{mPa\,s}$)~\cite{refId0,NEGADI2017124} are also used for cyclohexanol and DI water, in place of their actual values of $41.1$ and $0.8~\mathrm{mPa\,s}$~\cite{OSWAL200459}, respectively.
\begin{table*}[t]
\caption{\label{table1}%
Fluid properties used in the present study, at $T=25~^{\circ}$C~\cite{refId0,NEGADI2017124}, except cyclohexanol at $T=30~^{\circ}$C~\cite{OSWAL200459}.}
\begin{ruledtabular}
\begin{tabular}{lcc}
 & Density & Sound speed \\
 & $\rho$ & $C$ \\
Substance & (kg/m$^{3}$) & (m/s) \\
\colrule
DI water--glycerol (50\%~v/v) & 1130  & 1650 \\
DI water                      & 1000  & 1480 \\
Cyclohexanol                  & 941.5 & 1443 \\
Silicone oil (100\,cSt)       & 991   & 970  \\
\end{tabular}
\end{ruledtabular}

\vspace{1.5em}

\caption{\label{table2}%
Multiphase fluid combinations for the numerical study. The property
differences are $\Delta\rho=\rho_{\mathrm{d}}-\rho_{\mathrm{b}}$,
$\Delta C=C_{\mathrm{d}}-C_{\mathrm{b}}$ and
$\Delta\hat{Z}=(Z_{\mathrm{d}}-Z_{\mathrm{b}})/Z_{\mathrm{avg}}$, where the
subscripts d and b denote the dispersed and continuous phases, respectively.}
\begin{ruledtabular}
\begin{tabular}{llcccc}
 & & & $\Delta\rho$ & $\Delta C$ & $\Delta\hat{Z}$ \\
Combination & Dispersed phase & Continuous phase & (kg/m$^{3}$) & (m/s) & \\
\colrule
High contrast & DI water--glycerol (50\%~v/v) & Silicone oil (100\,cSt)
              & 139  & 680 & 0.639 \\
Low contrast  & DI water & Cyclohexanol
              & 58.5 & 37  & 0.086 \\
\end{tabular}
\end{ruledtabular}
\end{table*}

Numerical simulations are performed with an in-house Python solver based on a second-order finite-volume method, validated against the bidirectionally coupled framework of Thirisangu et al.~\cite{10.1063/5.0266640} (Appendix~\ref{app:validation}). The channel is modeled in its two-dimensional cross-section, which captures
the half-wavelength resonance across the width, and only the upper half ($y\geq0$) is solved, with symmetry imposed at
$y=0$, since the droplet is released on the channel axis. The governing equations are discretized with a second-order
finite-volume scheme on a staggered, uniform structured grid of 240\,300 cells ($1068\times225$, cell size
$h=0.356~\mu$m), selected to balance computational cost against solution accuracy (Appendix~\ref{app}), and the resulting
linear systems are solved with a sparse direct solver.

To determine the frequency response,
the first-order acoustic fields [Eqs.~(\ref{eq:3a})--(\ref{eq:3d})] are solved exclusively in the frequency domain. The viscous boundary layers at the channel walls, which are in contact with the
continuous phase only, are resolved directly on the grid: their thickness, $\delta=\sqrt{2\mu_b/(\rho_b\omega)}$, is
$4.7$--$4.9~\mu$m for the high-contrast system and $4.1~\mu$m for the low-contrast system, corresponding to about
$12-14$ grid cells. The droplet interface $\mathbf{x}_\Gamma(\theta)$ is tracked explicitly as a closed curve in polar coordinates centred at the droplet centre
$\mathbf{x}_c=(x_c,y_c)$,
\begin{equation}
\mathbf{x}_\Gamma(\theta)=\mathbf{x}_c+r(\theta)\,\mathbf{e}_r(\theta),\qquad
\mathbf{e}_r=(\cos\theta,\sin\theta)\tag{8},
\end{equation}
where $r(\theta)$ is the distance from the centre to the interface at polar angle $\theta$. The initial droplet is a circle,
$r(\theta)=r_0$. Because the flow is symmetric about the channel axis, $r(\theta)=r(-\theta)$, and the shape is
represented by a truncated Fourier series,
\begin{equation}
r(\theta)=a_0+\sum_{n=1}^{N}a_n\cos(n\theta),\tag{9}
\end{equation}
with $a_0$ the mean radius and $a_n$ the shape modes (modes above $N=24$ are filtered out to suppress numerical noise). The
interface curvature follows from $r(\theta)$ as
\begin{equation}
\kappa=\frac{r^{2}+2r'^{2}-r\,r''}{\left(r^{2}+r'^{2}\right)^{3/2}},\tag{10}
\end{equation}
with $'=\mathrm{d}/\mathrm{d}\theta$, and enters the normal stress balance through the surface tension, $\sigma\kappa$, which
is treated implicitly.

Instead of solving the phase-field transport equation [Eq.~(\ref{eq:4c})], the interface is advected as a material surface: at
each step, it is displaced along its local normal by $\delta=\mathbf{v}_s\cdot\mathbf{n}\,\Delta t$, which is the kinematic
condition equivalent to $\langle\partial_t\phi_s\rangle+\langle\mathbf{v}_s\cdot\nabla\phi_s\rangle=0$ for a sharp
interface. The shape $r(\theta)$ and the centre $\mathbf{x}_c$ are then recomputed from the displaced points, and the
droplet area, $A=\tfrac{1}{2}\int_0^{2\pi}r^{2}\,\mathrm{d}\theta=\pi r_0^{2}$, is restored by a uniform rescaling of
$r(\theta)$. The phase-field variable is reconstructed from the updated interface using the equilibrium profile of a diffuse interface \cite{CahnHilliard1958,Jacqmin1999,Yue2004},
\begin{equation}
\phi_s=\tanh\!\left(\frac{r(\theta)-|\mathbf{x}-\mathbf{x}_c|}{\sqrt{2}\,\epsilon_{pf}}\right),\tag{11}
\end{equation}
where $\phi_s=1$ in the dispersed phase and $\phi_s=-1$ in the continuous phase. The interface thickness is set by the grid, $\epsilon_{pf}=2h$, and the material properties vary smoothly across the
interface according to the volume fraction of the dispersed phase, $V_{\mathrm{f}}=(1+\phi_s)/2$:
$\rho_s=\rho_{\mathrm{b}}+(\rho_{\mathrm{d}}-\rho_{\mathrm{b}})\,V_{\mathrm{f}}$, and likewise for $\mu_s$ and $C_s$.

To capture the bidirectional coupling between the acoustic wave field and the hydrodynamic flow field, the first- and
second-order equations are solved sequentially at each slow time step. Initially, the first-order fields $(p_f,\boldsymbol{v}_f)$ are obtained by solving Eqs.~(\ref{eq:3a})--(\ref{eq:3d}) in the
frequency domain for the current background configuration $(\rho_s,\phi_s,C_s)$. These fields are then substituted into the
acoustic body force, Eq.~(\ref{rst}), to evaluate the time-averaged second-order fields from Eqs.~(\ref{eq:4a})--(\ref{eq:4b}),
which also provide the droplet translation velocity. The droplet is then moved, which updates $(\rho_s,\phi_s,C_s)$ and is
used to recompute the first-order fields at the next time step.

The time step is adapted to the droplet motion so that the same criterion applies to all droplet sizes and migration
times. During the initial start-up of the droplet (first $20~\mathrm{ms}$), where the acceleration and the deformation are
largest, a small step of $0.1$--$0.5~\mathrm{ms}$ is used. Afterwards, the step is chosen such that the droplet centre moves
by about $1~\mu\mathrm{m}$ (about three grid cells) per step, $\Delta t=1~\mu\mathrm{m}/|U|$, bounded between $0.5$ and
$50~\mathrm{ms}$. This keeps the interface displacement per step small relative to the grid size, while the step increases
automatically as the droplet decelerates towards the node. The simulation is stopped when the droplet centre reaches the
pressure node, $|x_{\mathrm{d}}|<0.05~\mu\mathrm{m}$.

This study considers only systems with a positive impedance contrast, characterized by droplets with greater density and speed of sound relative to the base fluid. Consequently, the observed droplet migration is strictly directed from the antinode to the pressure node.
\section{RESULTS AND DISCUSSION}
 In this section, the bidirectional coupling between the acoustic field and the droplet is first discussed. The effects of various factors including the size, location, and physical properties of the droplet on the resonance frequency shift are then examined. Finally, a frequency-hopping strategy for the effective migration of larger droplets is presented.
\subsection{Acousto-droplet coupling}\label{cop}
\begin{figure*}[ht]
    \centering
    \includegraphics[width=0.88\linewidth]{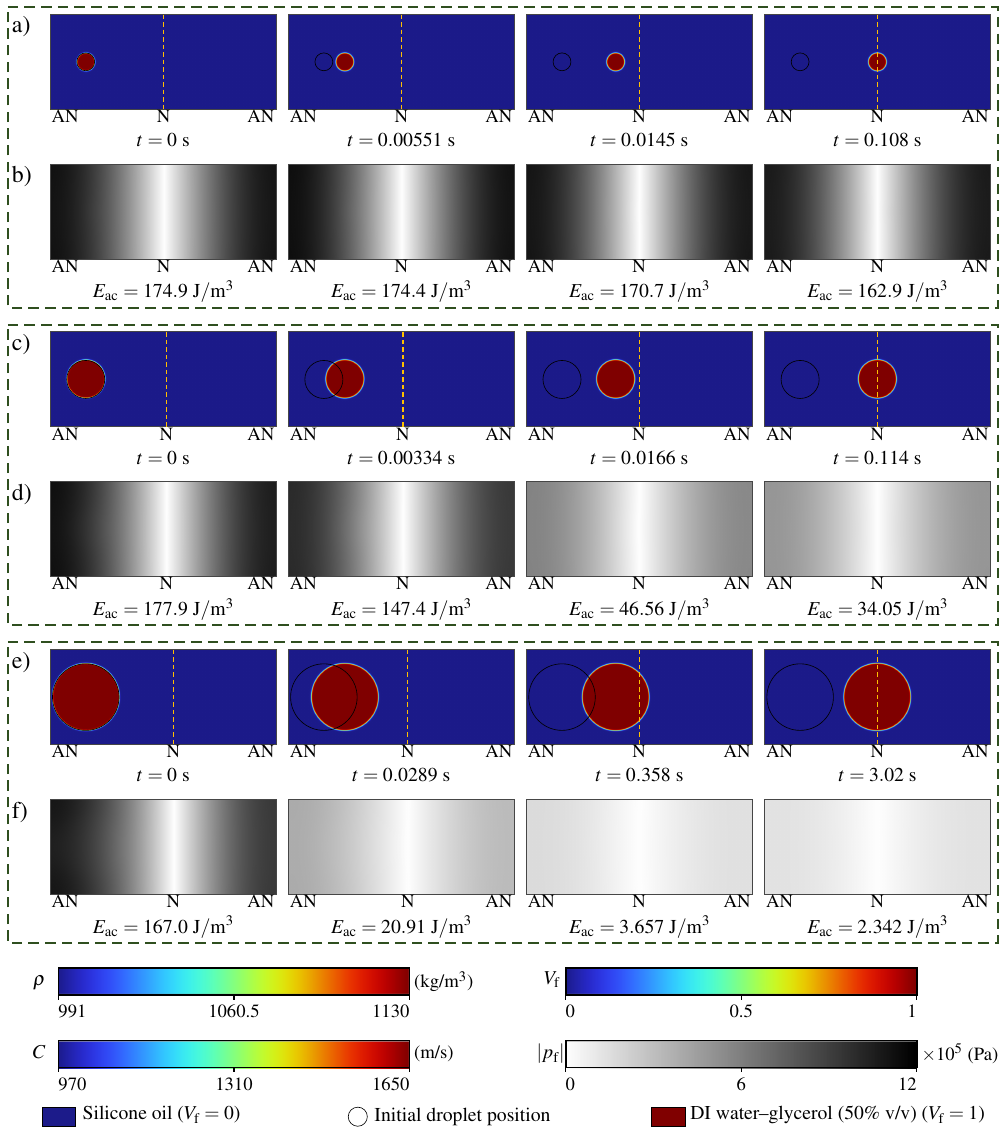}
    \caption{\label{fig2}Acoustic migration of a high-contrast ($\Delta\hat{Z}=0.639$) droplet from $|x_d|=130~\,\mathrm{\mu m}$ to the pressure node ($|x_{\mathrm{d}}|$ = 0). (a)~Small droplet ($r=15~\,\mu\mathrm{m}$) actuated at
  $f_{01}=1.2648~\,\mathrm{MHz}$ with $a=7.5~\,\mathrm{nm}$, and (b)~the
  corresponding first-order pressure magnitude $|p_{\mathrm{f}}|$. (c)~Intermediate droplet ($r=32~\,\mu\mathrm{m}$) at
  $f_{01}=1.2932~\,\mathrm{MHz}$ with $a=7~\,\mathrm{nm}$, and (d)~the
  corresponding $|p_{\mathrm{f}}|$. (e)~Large droplet ($r=56~\,\mu\mathrm{m}$)
  at $f_{01}=1.3846~\,\mathrm{MHz}$ with $a=6~\,\mathrm{nm}$, and (f)~the
  corresponding $|p_{\mathrm{f}}|$. AN and N mark the pressure antinodes and the
  node, and $E_{\mathrm{ac}}$ is the acoustic energy density. In the legend,
  $\rho$ and $C$ are the local density and speed of sound, and $V_f$ is the
  phase-field volume fraction of the dispersed phase. }
\end{figure*}
\begin{figure*}[tb]
    \centering
    \includegraphics[width=.88\linewidth]{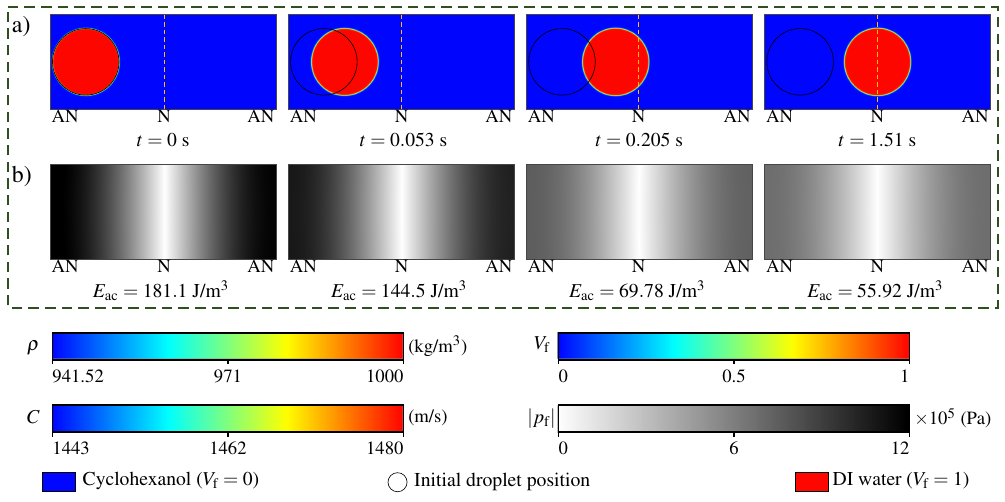}
    \caption{\label{fig3}Acoustically driven migration of a DI water droplet in cyclohexanol toward the pressure node for a low acoustic
contrast ($\Delta\hat{Z}=0.086$). (a)~Large droplet ($r=56~\,\mu\mathrm{m}$) starting at
$|x_{\mathrm{d}}|=130~\,\mu\mathrm{m}$, actuated at $f_{01}=1.8945~\,\mathrm{MHz}$ with $a=3.11~\,\mathrm{nm}$, and (b)~the
corresponding pressure magnitude $|p_{\mathrm{f}}|$. AN and N mark the antinodes and the node; $E_{\mathrm{ac}}$ is the
acoustic energy density. In the legend, $\rho$ and $C$ are the local density and speed of sound, and $V_f$ is the
volume fraction of the dispersed phase.  }
\end{figure*}
Figure~\ref{fig2} shows the migration of high-contrast droplets ($\Delta\hat{Z}=0.639$) of three sizes released at
$|x_{\mathrm{d}}|=130~\mu\mathrm{m}$, each actuated at the resonance frequency ($f_{01}$) of its initial configuration with a case-specific wall displacement amplitude ($a$) that is held fixed throughout the migration, together with the changes in the acoustic field induced by the droplet motion. A striking
feature is that the small droplet ($r=15~\mu\mathrm{m}$) reaches the pressure node within $t=0.108~\mathrm{s}$
[Fig.~\ref{fig2}(a)], whereas the large droplet ($r=56~\mu\mathrm{m}$) requires $t=3.02~\mathrm{s}$ [Fig.~\ref{fig2}(e)]. This ordering is opposite to that expected from classical acoustofluidic sorting based on Gor'kov theory [Eq.~(\ref{rs5})], in which the acoustic radiation force increases with droplet size and larger droplets are therefore driven fastest. The reversal hinders both the migration and the size-based sorting of large droplets.

The origin of this reversal lies in the bidirectional coupling between the droplet and the acoustic field. As the large droplet migrates [Fig.~\ref{fig2}(e)], it distorts the local acoustic field and detunes the cavity from
resonance [Fig.~\ref{fig2}(f)]. Within the first $35~\mu\mathrm{m}$ of travel (from $|x_{\mathrm{d}}|=130$ to
$95~\mu\mathrm{m}$), the acoustic energy density already decreases nearly eightfold, from $E_{\mathrm{ac}}=167.0$ to
$20.91~\mathrm{J/m^3}$, and it continues to fall to $2.342~\mathrm{J/m^3}$ as the droplet reaches the node, an overall reduction
of about seventy-fold. The resulting loss of pressure amplitude weakens the radiation force [Eq.~(\ref{rs5})] and renders
the migration slow and ineffective; in this regime, the bidirectional ($\text{droplet}\leftrightarrow\text{field}$)
coupling becomes decisive. The
small droplet, by contrast, perturbs the acoustic field only weakly [Fig.~\ref{fig2}(b)]: $E_{\mathrm{ac}}$ decreases only
from $174.9$ to $162.9~\mathrm{J/m^3}$, the cavity remains close to resonance, and the standing-wave pressure amplitude that
drives the migration is preserved throughout the transit. This contrast marks the limit of classical Gor'kov theory, which
assumes a droplet within the Rayleigh limit ($r\ll\lambda$) whose motion does not appreciably modify the incident field; the
coupling is then purely unidirectional ($\text{field}\rightarrow\text{droplet}$), and the size-dependent force law is
recovered.

Droplet size alone, however, does not govern the migration, since the density and speed of sound of the droplet and of the
continuous phase also play a major role. Figure~\ref{fig3} shows the migration of a large low-contrast droplet
($\Delta\hat{Z}=0.086$, $r=56~\mu\mathrm{m}$) actuated at the resonance frequency of its initial configuration with a fixed wall displacement amplitude. Although its size suggests a migration delay similar to that of the large high-contrast droplet, and despite its much
lower impedance contrast, the droplet reaches the node within $t=1.51~\mathrm{s}$ [Fig.~\ref{fig3}(a)], about
half the time required by its high-contrast counterpart of identical size and viscosity ($t=3.02~\mathrm{s}$)
[Fig.~\ref{fig2}(e)]. Its migration is initially slower, reaching $|x_{\mathrm{d}}|=95~\mu\mathrm{m}$ at
$t=0.053~\mathrm{s}$ compared with $0.0289~\mathrm{s}$, but it overtakes the high-contrast droplet by
$|x_{\mathrm{d}}|=40~\mu\mathrm{m}$ ($0.205$ versus $0.358~\mathrm{s}$) and arrives at the node first ($1.51$ versus
$3.02~\mathrm{s}$). The pressure field explains this behaviour [Fig.~\ref{fig3}(b)]: during migration, the acoustic energy density of the
low-contrast droplet decreases only about threefold, from $181.1$ to $55.92~\mathrm{J/m^3}$, whereas that of the
high-contrast droplet collapses by nearly seventy-fold, from $167.0$ to $2.342~\mathrm{J/m^3}$ [Fig.~\ref{fig2}(f)]. This behaviour again contradicts the prediction of Gor'kov theory, in which the radiation force scales as
$f_{\mathrm{ac}}\propto\varphi\,E_{\mathrm{ac}}$ [Eq.~(\ref{rs5})], so that a lower contrast factor $\varphi$ would be expected to
slow the migration. In the present case, however, the lower contrast also weakens the coupling between the droplet and the
acoustic field, thereby largely preserving $E_{\mathrm{ac}}$. The resulting gain in acoustic energy density more than
compensates for the reduction in $\varphi$, and the net radiation force remains larger during the later stage of migration.
These results show that strong bidirectional coupling is not determined by droplet size or impedance contrast alone, but
is strongest when the droplet is both large (comparable to the channel width) and of high acoustic impedance contrast with
the surrounding fluid. Such droplets consequently fail to migrate effectively under single-frequency actuation.
 \begin{figure*}[tb]
    \centering
    \includegraphics[width=1\linewidth]{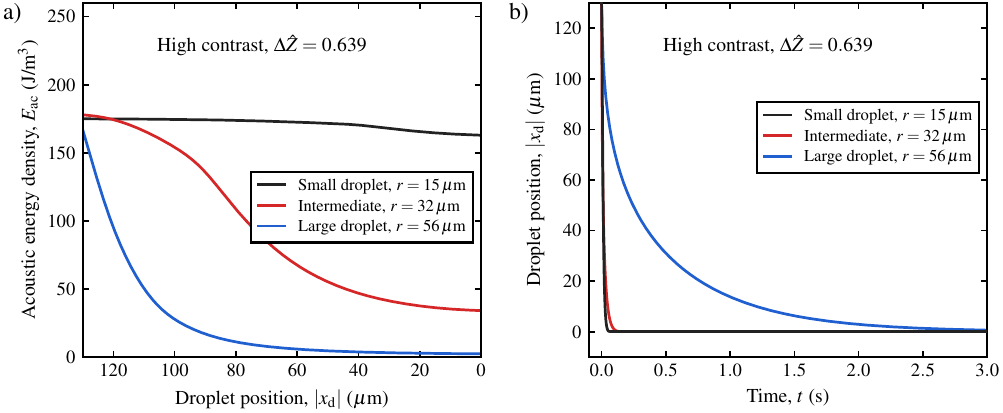}
    \caption{\label{fig6}Migration of high-contrast ($\Delta\hat{Z}=0.639$) droplets of different
  sizes. (a)~Acoustic energy density $E_{\mathrm{ac}}$ as a function of the
  droplet position $|x_{\mathrm{d}}|$, measured from the pressure node.
  (b)~Droplet position $|x_{\mathrm{d}}|$ as a function of time $t$. The acoustic
  energy density is
  $E_{\mathrm{ac}} = p_{\mathrm{a}}^{2}/(4\rho_{\mathrm{avg}}C_{\mathrm{avg}}^{2})$,
  where $p_{\mathrm{a}}$ is the first-order pressure amplitude, and
  $\rho_{\mathrm{avg}}$ and $C_{\mathrm{avg}}$ are the average density and speed
  of sound of the inhomogeneous fluid.}
\end{figure*}

The influence of this coupling on the acoustic energy density is quantified in Fig.~\ref{fig6}. Figure~\ref{fig6}(a) shows
$E_{\mathrm{ac}}$ as a function of the droplet position for the three droplet sizes. The small droplet produces negligible
resonance detuning and maintains a nearly constant $E_{\mathrm{ac}}$ during its transit (black curve). As the droplet size
increases, the detuning becomes progressively more pronounced: the intermediate droplet ($r=32~\mu\mathrm{m}$) reduces
$E_{\mathrm{ac}}$ from $177.9$ to $34.05~\mathrm{J/m^3}$ (red curve), whereas the large droplet almost entirely suppresses
it (blue curve). The corresponding trajectories are shown in Fig.~\ref{fig6}(b). Owing to the strong detuning, the large
droplet reaches the node slowest and the small droplet fastest, consistent with Fig.~\ref{fig2}. The intermediate droplet would therefore be expected to migrate at a rate between these two extremes.
Surprisingly, despite its appreciable detuning and the corresponding reduction in acoustic pressure
[Fig.~\ref{fig6}(a), red curve], it reaches the node at $t=0.114~\mathrm{s}$, comparable to the small droplet
($t=0.108~\mathrm{s}$) [Fig.~\ref{fig6}(b)]. Early in the migration, before the detuning develops, its larger size
drives it faster, so that it reaches $|x_{\mathrm{d}}|=95~\mu\mathrm{m}$ at $t=0.00334~\mathrm{s}$, compared with
$t=0.00551~\mathrm{s}$ for the small droplet [Figs.~\ref{fig2}(a) and \ref{fig2}(c)]. The subsequent loss of
$E_{\mathrm{ac}}$ offsets this initial advantage, so that both droplets arrive at the node at nearly the same time;
this balance between size and detuning is quantified in Sec.~\ref{sec:gamma}. The
physical mechanisms underlying these observations are examined systematically in the following sections.
\subsection{Resonance-frequency shift induced by droplet migration}
      \begin{figure*}[b]
    \centering
    \includegraphics[width=0.85\linewidth]{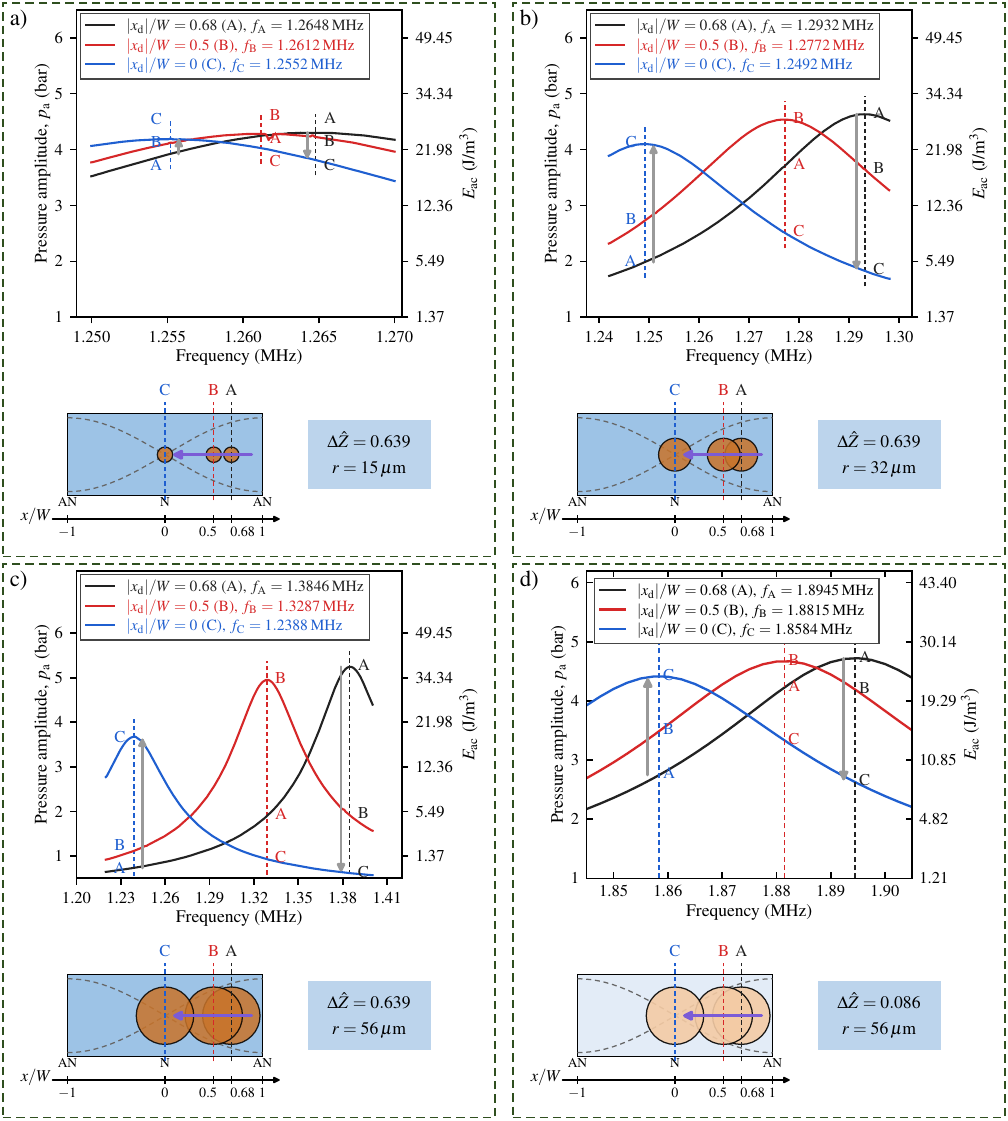}
    \caption{\label{fig4}Frequency response of the pressure amplitude $p_{\mathrm{a}}$ for a droplet
  at three positions: at the node (blue curve, C), midway between the node and
  the antinode (red curve, B), and near the antinode (black curve, A). The
  dashed lines mark the resonance frequencies $f_{\mathrm{A}}$,
  $f_{\mathrm{B}}$ and $f_{\mathrm{C}}$ of the three positions, and the
  letters on each line give the pressure amplitude of the three curves at that
  frequency. The right axis shows the corresponding acoustic energy density
  $E_{\mathrm{ac}}$. (a)~Small high-impedance-contrast droplet with wall
  amplitude $a=2.8\,\mathrm{nm}$. (b)~Intermediate-sized high-impedance-contrast
  droplet with wall amplitude $a=2.8\,\mathrm{nm}$. (c)~Large
  high-impedance-contrast droplet with wall amplitude $a=2.5\,\mathrm{nm}$. (d)~Large low-impedance-contrast droplet with wall amplitude
  $a=1.2\,\mathrm{nm}$. }
\end{figure*}
To identify the origin of the detuning observed in Figs.~\ref{fig2}, \ref{fig3} and \ref{fig6}, this section examines how
the droplet position shifts the resonance frequency of the system for different droplet sizes and impedance contrasts as shown in 
Fig.~\ref{fig4}. Since all droplets have a positive acoustic contrast factor with respect to the continuous phase, the
acoustic radiation force always drives them from the pressure antinode toward the pressure node. The frequency response
is therefore evaluated at three representative positions along the normalized channel width: near the antinode at
$|x_{\mathrm{d}}|/W=0.68$ (location A, the release position), at an intermediate position $|x_{\mathrm{d}}|/W=0.5$
(location B), and at the pressure node $|x_{\mathrm{d}}|/W=0$ (location C). The peak of each curve defines the resonance
frequency for that position ($f_{\mathrm{A}}$, $f_{\mathrm{B}}$, $f_{\mathrm{C}}$), and the labels on each vertical line
indicate the pressure amplitude that the same excitation produces when the droplet is at the other two positions. Since
the wall amplitude differs between the cases, the pressure amplitudes are compared within each panel rather than across
panels.

For the small droplet [Fig.~\ref{fig4}(a)], the resonance frequency shifts only from $f_{\mathrm{A}}=1.2648~\mathrm{MHz}$ to
$f_{\mathrm{C}}=1.2552~\mathrm{MHz}$, corresponding to $\Delta f=0.0096~\mathrm{MHz}$ ($\sim0.76\%$). The three curves nearly
overlap, so excitation at any of $f_{\mathrm{A}}$, $f_{\mathrm{B}}$ or $f_{\mathrm{C}}$ keeps the pressure amplitude, and hence
$E_{\mathrm{ac}}$, of the same order at all positions, and the droplet migrates to the channel centre with negligible
detuning, consistent with the nearly constant $E_{\mathrm{ac}}$ in Fig.~\ref{fig6}(a) (black curve). The large
high-contrast droplet [Fig.~\ref{fig4}(c)] behaves in the opposite manner. The curves for the three positions separate
widely, indicating severe position-dependent detuning, and the resonance shifts from $f_{\mathrm{A}}=1.3846~\mathrm{MHz}$ to
$f_{\mathrm{C}}=1.2388~\mathrm{MHz}$, corresponding to $\Delta f=0.146~\mathrm{MHz}$ ($\sim10.5\%$). Under single-frequency
excitation at $f_{\mathrm{A}}$, the pressure amplitude therefore falls from about $5.2~\mathrm{bar}$ at location A to about
$0.6~\mathrm{bar}$ at location C. The acoustic energy density cannot be sustained, the droplet velocity drops sharply near
the node, and the droplet reaches the node only after a severe delay ($t=3.02~\mathrm{s}$) [Fig.~\ref{fig6}(b)].

The intermediate droplet [Fig.~\ref{fig4}(b)] lies between these two limits. Its resonance shifts from
$f_{\mathrm{A}}=1.2932~\mathrm{MHz}$ to $f_{\mathrm{C}}=1.2492~\mathrm{MHz}$, corresponding to $\Delta f=0.044~\mathrm{MHz}$
($\sim3.4\%$), a considerably larger shift than for the small droplet. Under excitation at $f_{\mathrm{A}}$, the pressure
amplitude decreases from about $4.6~\mathrm{bar}$ at location A to about $1.9~\mathrm{bar}$ at location C. Despite this
reduction, the residual driving force remains sufficient to reach the node at a single fixed frequency,
consistent with Fig.~\ref{fig6}(b). The large low-contrast droplet [Fig.~\ref{fig4}(d)] shows only moderate detuning. Its resonance shifts from $f_{\mathrm{A}}=1.8945~\mathrm{MHz}$ to $f_{\mathrm{C}}=1.8584~\mathrm{MHz}$, a total shift of $\Delta f=0.036~\mathrm{MHz}$ ($\sim1.9\%$), smaller than that of the intermediate high-contrast droplet. Under excitation at $f_{\mathrm{A}}$, the pressure amplitude decreases from about $4.7$ to $2.6~\mathrm{bar}$, i.e.\ to about $56\%$; since $E_{\mathrm{ac}}\propto p_{\mathrm{a}}^2$, about one third of the initial acoustic energy density is retained at the node, twice the fraction retained by the intermediate droplet (about one sixth). Owing to its low impedance contrast ($\Delta\hat{Z}=0.086$), however, the droplet experiences a considerably weaker radiation force for a comparable acoustic energy density, and it therefore reaches the node later ($t=1.51~\mathrm{s}$) [Fig.~\ref{fig3}(a)] than the intermediate high-contrast droplet ($t=0.114~\mathrm{s}$) [Fig.~\ref{fig2}(c)]. Its moderate detuning nevertheless retains enough acoustic energy density for the droplet to reach the node under single-frequency actuation, markedly faster than the large high-contrast droplet ($t=3.02~\mathrm{s}$).

These results show that a large droplet with a high impedance contrast induces severe resonance detuning during
migration. Since the droplet is always released at location A, the choice of the excitation frequency determines how the
pressure amplitude, and hence the migration velocity, varies along its path [Fig.~\ref{fig4}(c)]. Excitation at
$f_{\mathrm{A}}$, which favours the region near the antinode, yields
$p_{\mathrm{A}}^{f_{\mathrm{A}}}>p_{\mathrm{B}}^{f_{\mathrm{A}}}>p_{\mathrm{C}}^{f_{\mathrm{A}}}$, so the droplet initially
migrates rapidly but slows markedly as it approaches the node. Excitation at $f_{\mathrm{C}}$, which favours the node,
reverses this ordering ($p_{\mathrm{A}}^{f_{\mathrm{C}}}<p_{\mathrm{B}}^{f_{\mathrm{C}}}<p_{\mathrm{C}}^{f_{\mathrm{C}}}$): the
droplet starts with an unacceptably low velocity near the release position but accelerates as it migrates toward the
node. Excitation at the intermediate frequency $f_{\mathrm{B}}$ maximizes the pressure at the intermediate position
($p_{\mathrm{A}}^{f_{\mathrm{B}}}<p_{\mathrm{B}}^{f_{\mathrm{B}}}>p_{\mathrm{C}}^{f_{\mathrm{B}}}$), so the velocity peaks midway
and remains low near both the release position and the node. No single excitation frequency can therefore maintain a high
pressure amplitude along the entire migration path of a large, high-contrast droplet, which renders single-frequency
actuation inherently ineffective. This position-dependent loss of driving force makes the migration, and hence the sorting, of large, high-contrast droplets slow and unpredictable. To elucidate these migration dynamics fully, the following sections systematically
analyze the influence of each key parameter.
\subsection{Resonance frequency shift due to droplet size and location}
\begin{figure}[t]
\centering
\includegraphics[width=1\linewidth]{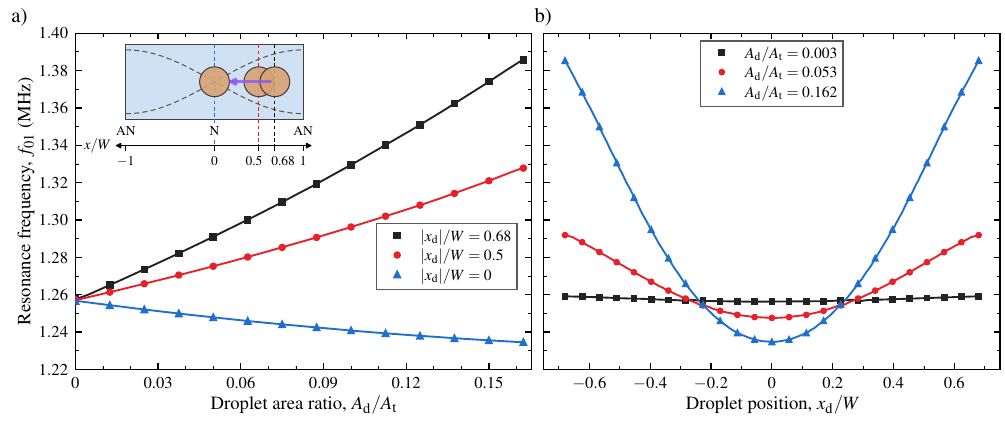}
\caption{\label{fig7}Resonance frequency $f_{01}$ of the channel containing a high-contrast droplet ($\Delta\hat{Z}=0.639$).
(a)~Variation of $f_{01}$ with the droplet area ratio $A_{\mathrm{d}}/A_{\mathrm{t}}$, where $A_{\mathrm{d}}$ is the
droplet area and $A_{\mathrm{t}}$ is the channel cross-sectional area, for droplets located near the antinode
($|x_{\mathrm{d}}|/W=0.68$, black squares), at the intermediate position ($|x_{\mathrm{d}}|/W=0.5$, red circles) and at the
node ($|x_{\mathrm{d}}|/W=0$, blue triangles). The limit $A_{\mathrm{d}}/A_{\mathrm{t}}\rightarrow0$ corresponds to the
homogeneous channel. (b)~Variation of $f_{01}$ with the droplet position $x_{\mathrm{d}}/W$ for
$A_{\mathrm{d}}/A_{\mathrm{t}}=0.003$ (black squares, $r=8~\mu\mathrm{m}$), $0.053$ (red circles, $r=32~\mu\mathrm{m}$) and
$0.162$ (blue triangles, $r=56~\mu\mathrm{m}$).}
\end{figure}

The position-dependent detuning identified in Fig.~\ref{fig4} is generalized in Fig.~\ref{fig7}, which shows the resonance
frequency $f_{01}$ as a function of droplet size and position. Figure~\ref{fig7}(a) presents $f_{01}$ against the droplet
area ratio, $A_{\mathrm{d}}/A_{\mathrm{t}}$, for three droplet positions. As $A_{\mathrm{d}}/A_{\mathrm{t}}\rightarrow0$, the
three curves converge to the resonance frequency of the homogeneous channel, and the frequency shift increases nearly
linearly with droplet size. A droplet near the antinode ($|x_{\mathrm{d}}|/W=0.68$) consistently raises $f_{01}$ above this
homogeneous limit (positive shift), whereas a droplet at the node ($|x_{\mathrm{d}}|/W=0$) lowers it (negative shift). At the
intermediate position ($|x_{\mathrm{d}}|/W=0.5$), the shift remains positive and significant, although smaller than near the
antinode. For small droplets ($A_{\mathrm{d}}/A_{\mathrm{t}}\ll1$), the frequency deviation between the nodal (blue curve)
and antinodal (black curve) positions is minimal, so single-frequency actuation remains effective throughout the
migration, consistent with the position-based frequency response of the small droplet [Fig.~\ref{fig4}(a)]. For larger
droplets ($A_{\mathrm{d}}/A_{\mathrm{t}}>0.1$), the deviation between the node and the antinode becomes substantial. A fixed
excitation frequency then cannot follow the resonance as the droplet migrates, and the resulting dynamic detuning hinders
the migration, as observed in Fig.~\ref{fig4}(c).

Figure~\ref{fig7}(b) resolves this dependence continuously along the migration path. For each droplet size, $f_{01}$ is
symmetric about the channel centre and decreases monotonically as the droplet moves from the antinode
($|x_{\mathrm{d}}|/W=0.68$) toward the node ($|x_{\mathrm{d}}|/W=0$), and the decrease becomes more pronounced as the
droplet size increases. All curves intersect near $|x_{\mathrm{d}}|/W\approx0.23$ at the homogeneous resonance frequency,
where the frequency shift changes sign: it is positive between this position and the antinode and negative between this
position and the node, which explains the opposite signs of the shifts at $|x_{\mathrm{d}}|/W=0.5$ and $0$ in
Fig.~\ref{fig7}(a). This monotonic decrease of the resonance frequency is consistent with the classical analysis of the
resonance frequency shift in an acoustic chamber containing a rigid sphere reported by Leung
\textit{et al.}~\cite{10.1121/1.388043}. 
\subsection{Resonance frequency shift due to the droplet's acoustic properties }
\begin{figure*}[ht]
\centering
\includegraphics[width=1\linewidth]{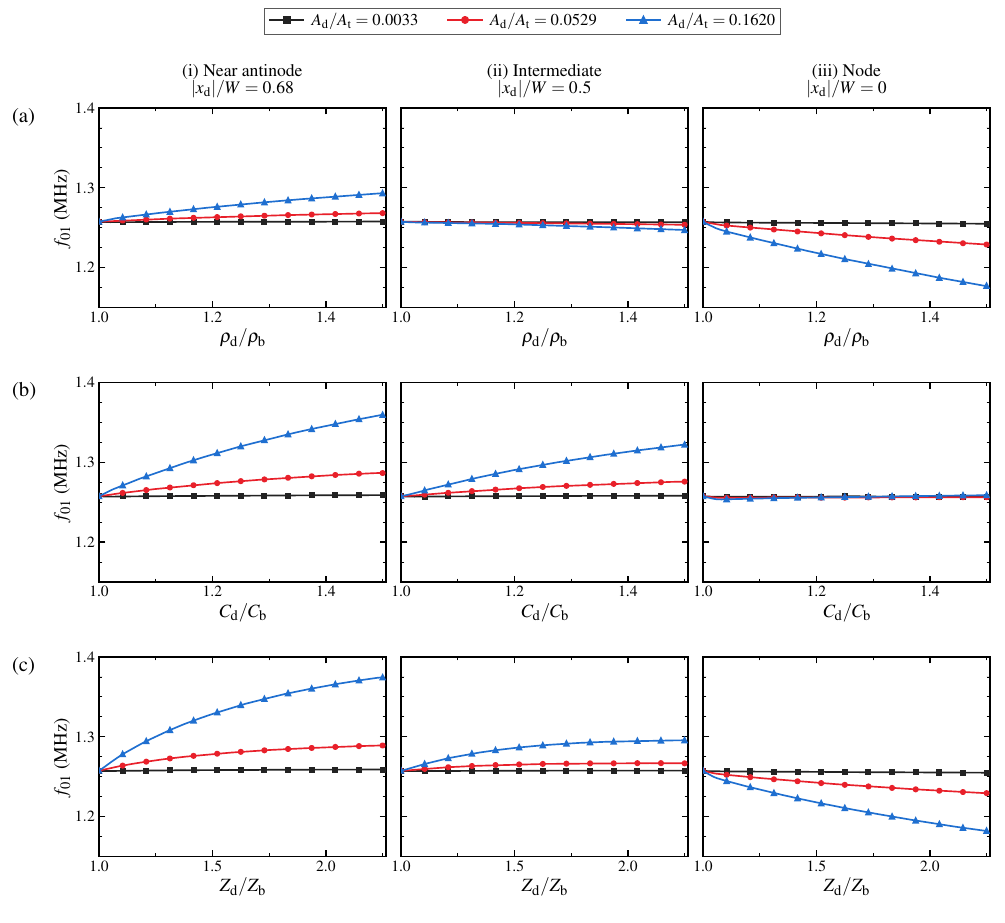}
\caption{\label{fig11}Dependence of the resonance frequency $f_{01}$ on the acoustic properties of the droplet. (a)~Variation of $f_{01}$ with the density ratio $\rho_{\mathrm d}/\rho_{\mathrm b}$ at a constant speed-of-sound ratio, $C_{\mathrm d}/C_{\mathrm b}=1$. (b)~Variation of $f_{01}$ with the speed-of-sound ratio $C_{\mathrm d}/C_{\mathrm b}$ at a constant density ratio, $\rho_{\mathrm d}/\rho_{\mathrm b}=1$. (c)~Variation of $f_{01}$ with the impedance ratio $Z_{\mathrm d}/Z_{\mathrm b}$, where density and speed of sound are scaled simultaneously and equally ($\rho_{\mathrm d}/\rho_{\mathrm b}=C_{\mathrm d}/C_{\mathrm b}$). In all panels the droplet is placed (i)~near the pressure antinode ($|x_{\mathrm d}|/W=0.68$), (ii)~at an intermediate position ($|x_{\mathrm d}|/W=0.5$), and (iii)~at the pressure node ($|x_{\mathrm d}|/W=0$), for three droplet area ratios $A_{\mathrm d}/A_{\mathrm t}$. The dotted line marks $f_{01}$ for a droplet with the same properties as the base fluid. The subscripts d and b denote the dispersed droplet and the continuous base fluid, respectively; $\rho$, $C$ and $Z$ are the density, speed of sound and acoustic impedance. The channel is driven with a constant wall amplitude $a=9\,\mathrm{nm}$. }
\end{figure*}

  In addition to droplet position and size, the acoustic impedance of the droplet governs the resonance frequency shift.
To isolate this effect, silicone oil is retained as the continuous phase, while the dispersed phase is modelled as a
hypothetical fluid whose density and speed of sound are prescribed as ratios to those of the continuous phase.
Figure~\ref{fig11}(a) shows the effect of the density ratio ($\rho_{\mathrm{d}}/\rho_{\mathrm{b}}>1$) at a fixed sound-speed
ratio ($C_{\mathrm{d}}/C_{\mathrm{b}}=1$) for three droplet sizes and the three positions considered previously. Near the
antinode, the resonance frequency increases monotonically with the density ratio [Fig.~\ref{fig11}(a)(i)], whereas at the
node it decreases [Fig.~\ref{fig11}(a)(iii)], and at the intermediate position it deviates only marginally from its
homogeneous value [Fig.~\ref{fig11}(a)(ii)]. An increase in droplet density therefore shifts the resonance frequency in
opposite directions from its homogeneous baseline, depending on the droplet position.
  \\  \indent The speed of sound acts differently [Fig.~\ref{fig11}(b)], where the sound-speed ratio is increased
($C_{\mathrm{d}}/C_{\mathrm{b}}>1$) at a fixed density ratio ($\rho_{\mathrm{d}}/\rho_{\mathrm{b}}=1$). Near the antinode, a
higher sound speed produces a large positive frequency shift [Fig.~\ref{fig11}(b)(i)], which diminishes steadily as the
droplet moves toward the node [Fig.~\ref{fig11}(b)(ii)]. At the node, the resonance frequency remains essentially
unchanged irrespective of droplet size [Fig.~\ref{fig11}(b)(iii)]. The impedance contrast should therefore not be viewed in isolation: the detuning behaviour is
governed entirely by the individual contributions of density and sound speed that constitute it. Changing the droplet size scales the magnitude of these shifts, while their spatial
pattern remains unchanged. 

Figure~\ref{fig11}(c) captures the combined effect of droplet size and impedance contrast ($\rho_{\mathrm{d}}/\rho_{\mathrm{b}}=C_{\mathrm{d}}/C_{\mathrm{b}}$, so that
$Z_{\mathrm{d}}/Z_{\mathrm{b}}=(\rho_{\mathrm{d}}/\rho_{\mathrm{b}})^2$), and thereby explains
the migration of a large droplet ($A_{\mathrm{d}}/A_{\mathrm{t}}=0.162$) with a low as well as a high impedance contrast.
For the low-impedance case, taking $Z_{\mathrm{d}}/Z_{\mathrm{b}}=1.05$, the resonance frequency changes only weakly along
the migration path, by $\Delta f_{01}=0.019~\mathrm{MHz}$ ($\sim1.5\%$) between $|x_{\mathrm{d}}|/W=0.68$ and $0$ [Fig.~\ref{fig11}(c)(i) and (iii)]. This weak
detuning explains why single-frequency actuation remains sufficient for the large low-contrast droplet (Fig.~\ref{fig3}).
For the high-impedance case ($Z_{\mathrm{d}}/Z_{\mathrm{b}}=2.25$), by contrast, the resonance frequency rises above
its homogeneous value near the antinode and falls below it at the node, giving a total shift of
$\Delta f_{01}=0.193~\mathrm{MHz}$ ($\sim14\%$) between the same positions. This strong detuning
explains the slow migration of the large high-contrast droplet [Figs.~\ref{fig2}(e) and (f)] and confirms that
single-frequency actuation is inherently inadequate for the efficient migration of large, high-impedance-contrast
droplets.
\begin{figure*}[b]
\centering
\includegraphics[width=0.6\linewidth]{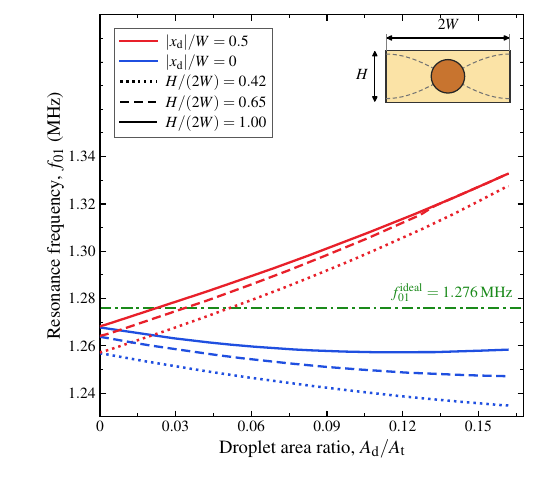}
\caption{\label{fig14}Dependence of the resonance frequency $f_{01}$ on the droplet area ratio $A_{\mathrm d}/A_{\mathrm t}$ for three channel heights, $H/(2W)=0.42$, $0.65$ and $1.00$ (dotted, dashed and solid lines respectively), at a fixed channel width $2W=380\,\mu\mathrm{m}$ and wall amplitude $a=9\,\mathrm{nm}$. The droplet is located at the pressure node ($|x_{\mathrm d}|/W=0$, blue) or at an intermediate position ($|x_{\mathrm d}|/W=0.5$, red). The dash--dotted green line marks the resonance frequency of the ideal  fluid, $f_{01}^{\mathrm{ideal}}=1.276\,\mathrm{MHz}$. The dispersed phase is a water--glycerol mixture (50\%~v/v) and the continuous phase is silicone oil.}  
\end{figure*}
\subsection{Resonance frequency shift due to channel height }
Figure \ref{fig14} shows the resonance frequency as a function of channel height
and droplet size. Under homogeneous conditions ($A_d/A_t = 0$), increasing the
channel height raises the resonance frequency toward its inviscid value
($f_{01}^{\mathrm{ideal}} = C_b/\lambda = 1.276$~MHz, with
$\lambda = 2 \times 2W$) (green line), owing to the reduced relative acoustic
boundary-layer fraction ($\delta/H \ll 1$). For the inhomogeneous system
($A_d/A_t > 0$), channel height does not alter the droplet-size trend. The
offset established at $A_d/A_t = 0$ is retained as the droplet grows, with
the curves preserving their ordering across the full droplet-size range. As the droplet size increases, a negative frequency shift develops at the
node ($|x_{\mathrm{d}}|/W = 0$) and a positive shift at the intermediate position
($|x_{\mathrm{d}}|/W = 0.5$). Near-antinode results ($|x_{\mathrm{d}}|/W = 0.68$) are omitted,
since holding $A_d/A_t$ fixed requires the droplet size to scale with channel
height, and the near-wall region cannot accommodate the correspondingly
larger droplets at greater heights.
\subsection{Theoretical approximation to predict resonance frequency shift}
The foregoing results establish that the ineffective migration of large,
high-impedance-contrast droplets under single-frequency excitation originates
from a dynamic shift in the system resonance. Frequency hopping is
therefore inevitable. The required frequency-hopping bandwidth is set by the resonance
shift between the two extreme droplet positions, yet obtaining it demands
either time-consuming numerical simulation or laborious experimental
calibration. To address this complexity, a simplified algebraic expression is proposed to predict the system's resonance frequency based on the droplet's size, position, material properties, and channel dimensions:
\begin{gather}
\frac{\Delta f_0}{f_h} = \biggl( \frac{A_d}{A_t} \biggr) \psi,
\tag{12}\label{rss}
\end{gather}
\begin{figure*}[t]
    \centering
    \includegraphics[width=0.75\linewidth]{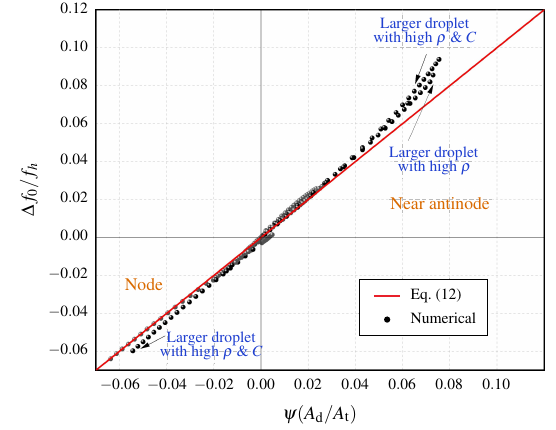}
    \caption{\label{fig22}Validation of the simplified expression, Eq.~(\ref{rss}), against simulations. The relative resonance frequency shift $\Delta f_{0}/f_{h}$ caused by the fluid inhomogeneity is plotted against $\psi(A_{\mathrm d}/A_{\mathrm t})$. The red line is Eq.~(\ref{rss}) and the symbols are the numerical results, obtained at a fixed wall amplitude $a=6\,\mathrm{nm}$ for a droplet at the pressure node (negative values) and near the pressure antinode (positive values). The simulations cover variations in droplet size, in the acoustic impedance contrast between the droplet and the base fluid, and in the channel dimensions.}
    \end{figure*}
 where $\Delta f_0 = f_0 - f_h$ refers to the resonance frequency shift due to inhomogeneity, $f_0$ is the system resonance frequency, $f_h$ is the homogeneous resonance frequency which must be updated for each channel height (see Fig.~\ref{fig14}). $A_d$ is the droplet area, $A_t=2WH$ is the channel cross-sectional area, $\psi = \left\{ \frac{f_1}{3} [\sin^2(kx_{\mathrm{d}})] - \frac{f_2}{2} [\cos^2(kx_{\mathrm{d}})] \right\} \pi$, $k$ is the wave number ($k = \frac{2\pi f_h}{C_b}$), where $x_{\mathrm{d}}$ is the effective droplet position: $x_{\mathrm{d}} = x$ for a droplet near the pressure antinode, and $x_{\mathrm{d}} = r/2$ for a droplet at the node, with $r$ the droplet radius. $f_1$ and $f_2$ are the coefficients, with $f_1 = 1 - \tilde{k}$, $\tilde{k} = \frac{k_d}{k_b} = \frac{\rho_b (C_b)^2}{\rho_d (C_d)^2}$ and $f_2 = \frac{2(R - 1)}{(2R + 1)}$, $R = \frac{\rho_d}{\rho_b}$ suffix $d$, $b$ refers to droplet and continuous base medium. The equation above [Eq. (\ref{rss})] is used to predict the resonance frequency shift arising from the introduction of the positive contrast droplet. Evaluating Eq. (\ref{rss}) at the node and the release position  yields the following simplified equation:
\begin{gather}
 \Delta f_s=f_h\,\frac{A_d}{A_t}\,\Delta \psi.\tag{13}\label{14}
\end{gather}
 where $\Delta \psi=\psi_{An}-\psi_n$, the subscripts $n$ and $An$ refer to the node and the antinode, respectively
[$\psi_{An}=\psi(x_{An})$, $\psi_n=\psi(x_n)$], and $\Delta f_s=f_{0An}-f_{0n}$ is the resonance-frequency band between the
antinode and the node. Equation~(\ref{14}) thus predicts the bandwidth required for a given configuration, and frequency
hopping across this bandwidth ensures effective droplet migration.

 Figure \ref{fig22} shows the validation comparison between the theoretical predictions and the numerical results. The validation set covers the following ranges. The channel aspect ratio ($H/2W$) is increased from $0.42$ to $1.00$ (with a fixed width $2W = 380~\mu\text{m}$). The droplet position is evaluated at the node ($|x_{\mathrm{d}}|/W= 0$) and near the antinode ($|x_{\mathrm{d}}|/W=0.68$) alone. The droplet area ratio ($A_d/A_t$) is considered from $1.6 \times 10^{-3}$ up to $0.162$. Furthermore, the droplet density ratio ($\rho_d/\rho_b$) and the speed of sound ratio ($C_d/C_b$) are evaluated up to $1.5$, while the acoustic impedance ratio ($Z_d/Z_b$) is considered up to $2.25$ by keeping the base fluid property as fixed ($C_b = 970~\mathrm{m/s},~ \rho_b = 991~\mathrm{kg/m^3}$). The expression performs well at moderate variations but deviates by up to 17\% when both $A_d/A_t \ge 0.13$ and $\rho_d/\rho_b \ge 1.4$.
\subsection{Criterion for strong droplet–field coupling}\label{sec:gamma}
\begin{figure*}[!ht]
\centering
\includegraphics[width=0.7\linewidth]{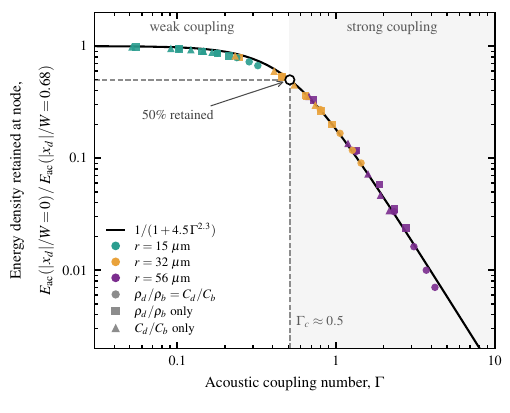}
\caption{\label{fig:gamma}Fraction of the acoustic energy density retained when the droplet reaches the node,
$E_{\mathrm{ac}}(|x_d|/W=0)/E_{\mathrm{ac}}(|x_d|/W=0.68)$, as a function of the acoustic coupling number $\Gamma$
[Eq.~(\ref{15})], with the quality factor estimated as $Q=H/\delta$ (logarithmic axes). The symbols show the
frequency response of a water--glycerol droplet in silicone oil whose density and/or speed of sound are
1.1--1.5 times those of the carrier fluid; colour denotes the droplet radius and marker shape the varied
property. The solid line is the fit $1/(1+4.5\,\Gamma^{2.3})$ ($R^2=0.998$). The vertical dashed lines and open circle
mark the critical coupling number $\Gamma_c\approx0.5$, at which 50\% of the acoustic energy density is
retained and which separates weak from strong coupling.}
\end{figure*}

Whether a single frequency can drive the droplet effectively depends on the strength of the droplet--field coupling, which Fig.~\ref{fig:gamma} relates to the acoustic energy density retained at the node, plotted against the acoustic coupling number. The droplet-induced resonance shift between the release position and the node follows from Eq.~(\ref{14}); its effect, however, depends on the sharpness of the resonance. A sharp resonance loses energy under a small detuning, whereas a broad one tolerates a larger shift. This sharpness is measured by the quality factor $Q$, which in the present channel is set by the viscous boundary layers on the walls, $Q\approx H/\delta$, where $H$ is the channel height and $\delta=\sqrt{2\mu_b/(\rho_b\omega_h)}$ is the boundary-layer thickness at the homogeneous resonance frequency $f_h$. Combining the shift with $Q$ gives the acoustic coupling number,
\begin{equation}
\Gamma=\frac{H}{\delta}\,\frac{A_{\mathrm{d}}}{A_{\mathrm{t}}}\,\Delta\psi.\tag{14}\label{15}
\end{equation}
For the present channel ($380\times160~\mu\mathrm{m}^2$), $Q\approx32$ for the high-contrast system, giving $\Gamma=0.25$, $1.10$ and $3.21$ for the
small, intermediate and large droplets. To test the criterion beyond these migration cases, the frequency response was computed for droplets of the three
sizes ($r=15,~32,~56~ \mu m)$ whose density $(\rho_d)$ and speed of sound $(C_d)$ were increased, separately and together, to 1.1--1.5 times those of the
carrier fluid $(\rho_b,~ C_b)$. The fraction of the acoustic energy density retained at the node
follows a single curve for all cases (Fig.~\ref{fig:gamma}), irrespective of droplet size and of the property varied, and is well described by $1/(1+4.5\,\Gamma^{2.3})$ ($R^2=0.998$). The coupling number thus separates two regimes: for $\Gamma\ll1$ the coupling is weak and the droplet migrates in an essentially unchanged acoustic field, whereas for $\Gamma\gtrsim1$ the coupling is strong and the droplet's own migration severely depletes the acoustic energy density that drives it. The share of
the channel cross-section occupied by the droplet, weighted by the acoustic contrast through $\Delta\psi$ and by the
damping of the cavity through $Q$, rather than the droplet size $(r)$ relative to the wavelength $(\lambda)$, thus controls the
transition.

The coupling number measures the loss of driving field, not the transit time, which also depends on the droplet
size through the radiation force. Since the migration speed scales as $r^2E_{\mathrm{ac}}$, the intermediate droplet
is initially driven about $(32/15)^2\approx4.6$ times more strongly than the small droplet and moves ahead
[Fig.~\ref{fig2}(a) and \ref{fig2}(c)]. Near the node, however, it retains only 19\% of its acoustic energy density against 93\% for
the small droplet, so that $r^2E_{\mathrm{ac}}$ becomes nearly equal for both ($4.6\times0.19/0.93\approx0.95$). As
most of the transit time is spent in this final approach, the two droplets reach the node almost together
($t=0.108$ and $0.114$~s) despite their very different coupling numbers ($\Gamma=0.25$ and $1.10$). 
\subsection{A frequency-hopping strategy for the migration of large, high-impedance-contrast droplets}
\begin{figure*}[!ht]
    \centering
    \includegraphics[width=1\linewidth]{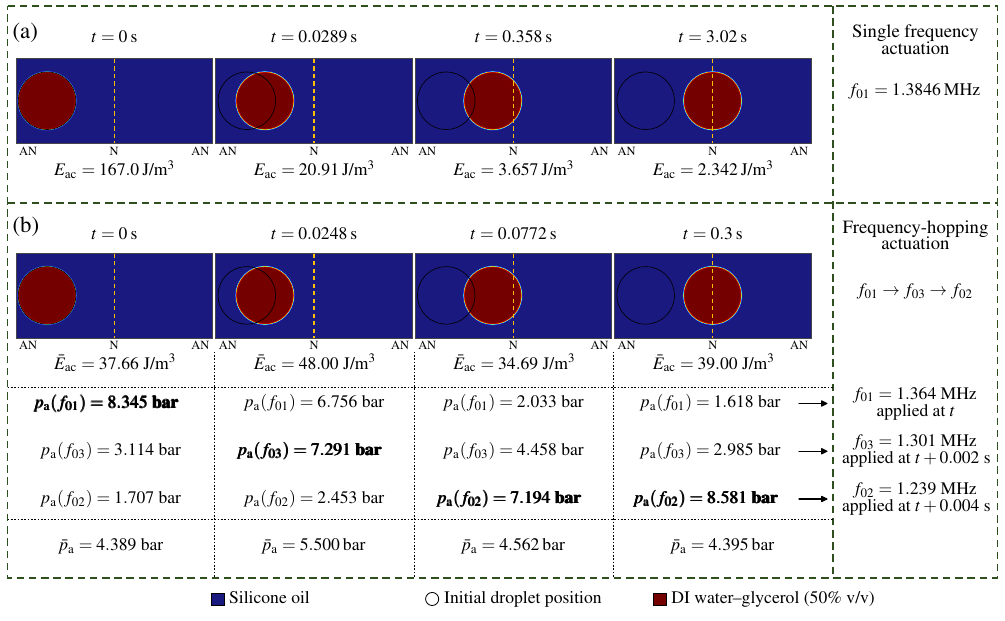}
    \caption{\label{fig23}Acoustic manipulation of a large, high-impedance-contrast droplet ($\Delta\hat Z=0.639$, $r=56\,\mu\mathrm{m}$) driven at a wall amplitude $a=6\,\mathrm{nm}$. (a)~Droplet migration under single-frequency actuation at $f_{01}=1.3846\,\mathrm{MHz}$. (b)~Droplet migration under frequency-hopping actuation with $f_{01}=1.364\,\mathrm{MHz}$, $f_{02}=1.239\,\mathrm{MHz}$ and $f_{03}=1.301\,\mathrm{MHz}$, applied in the order $f_{01}$, $f_{03}$, $f_{02}$ at $t$, $t+0.002\,\mathrm{s}$ and $t+0.004\,\mathrm{s}$, respectively; the bold entries mark the largest pressure amplitude at each instant. $\bar{E}_{\mathrm{ac}}$ and $\bar{p}_{\mathrm a}$ are the mean acoustic energy density and mean pressure amplitude at the three frequencies.}
\end{figure*}

The migration under single-frequency actuation and frequency hopping is compared in Fig.~\ref{fig23}. Figure~\ref{fig23}(a),
reproduced from Fig.~\ref{fig2}(e) for completeness, confirms that single-frequency excitation is ineffective for a
large, high-impedance-contrast droplet: as the cavity detunes, $E_{\mathrm{ac}}$ decays from $167.0$ to
$2.342~\mathrm{J/m^3}$, and the droplet reaches the node only at $t=3.02~\mathrm{s}$. To overcome this limitation, frequency hopping is applied across the bandwidth bounded by the two extreme droplet positions [Fig.~\ref{fig23}(b)].
Equation~(\ref{rss}) predicts resonance frequencies of $f_{01}=1.364~\mathrm{MHz}$ near the antinode
($|x_{\mathrm{d}}|/W=0.68$) and $f_{02}=1.239~\mathrm{MHz}$ at the node ($|x_{\mathrm{d}}|/W=0$); the predicted $f_{01}$ agrees
with the numerical value ($1.3846~\mathrm{MHz}$) to within $1.5\%$. These limiting frequencies define an operational
bandwidth of $\Delta f_{s}=0.125~\mathrm{MHz}$.
In experiments, hopping across a larger number of frequencies within the predicted band is straightforward with a standard function generator. For simplicity, three hopping frequencies are implemented here: $f_{01}=1.364~\mathrm{MHz}$, $f_{03}=(f_{01}+f_{02})/2=1.301~\mathrm{MHz}$ and $f_{02}=1.239~\mathrm{MHz}$, with a switching interval of $t_h=2~\mathrm{ms}$. The cavity energy builds up on the time scale $\tau_E=Q/(2\pi f)\le4.1~\mu$s~\cite{PhysRevE.92.063018}, reaching
95\% of its steady value within $8\tau_E\approx33~\mu$s, i.e., within 2\% of the dwell time $t_h=2$~ms, so
the first-order field can be computed in the frequency domain at every step. As the pressure amplitudes in Fig.~\ref{fig23}(b) show, each frequency dominates the acoustic
field over a distinct part of the migration path: $f_{01}$ near the release position
($p_{\mathrm{a}}=8.345~\mathrm{bar}$), $f_{03}$ at the intermediate position ($7.291~\mathrm{bar}$), and $f_{02}$ as the
droplet approaches and reaches the node ($7.194$ and $8.581~\mathrm{bar}$). Although the pressure amplitude of each individual frequency varies along the path, at every droplet position at least
one of the three frequencies provides a high pressure amplitude. Consequently, the averaged acoustic energy density,
$\bar{E}_{\mathrm{ac}}$, remains within $34.69$--$48.00~\mathrm{J/m^3}$ throughout the migration, rather than collapsing as under single-frequency actuation. As a
result, the droplet reaches $|x_{\mathrm{d}}|=40~\mu\mathrm{m}$ at $t=0.0772~\mathrm{s}$, compared with $0.358~\mathrm{s}$
under single-frequency excitation, and arrives at the node at $t=0.3~\mathrm{s}$, an approximately tenfold reduction in transit time
[Figs.~\ref{fig23}(a) and (b)]. Frequency-hopping thus restores the acoustic driving field that is lost to detuning
and enables efficient migration, and hence sorting of large, high-impedance-contrast droplets.
\section{Conclusion}
This study examines the acoustophoretic migration of positive-contrast droplets in a resonant microchannel while explicitly accounting for the bidirectional coupling between the droplet and the acoustic field. The central finding is that a migrating droplet is not a passive tracer of the standing wave: as it moves, it continuously shifts the resonance of the system that drives it. A systematic analysis of droplet position, droplet size, channel geometry and material properties identifies when this feedback becomes decisive, and the transition is captured by the acoustic coupling number ($\Gamma)$. For $\Gamma\ll1$ the coupling is weak: the resonance shift along the migration path is negligible and classical, unidirectional Gor'kov behaviour is recovered, as for small droplets. For $\Gamma\gtrsim1$ the coupling is strong: a large, high-impedance-contrast droplet severely depletes the acoustic energy density that drives it, and the expected size-dependent ordering is reversed, with the largest droplets reaching the node last. The detuning is governed not by the impedance contrast as a whole, but by its individual density and sound-speed contributions, which shift the resonance in opposite or common directions depending on the droplet position.

These results expose a fundamental limitation of single-frequency acoustofluidic manipulation: it suffices in the weak-coupling regime, but in the strong-coupling regime no fixed frequency can maintain the driving field along the migration path. A frequency-hopping strategy overcomes this by hopping between the resonance frequencies of the extreme droplet positions and an intermediate frequency, with the band bounds predicted by a simple algebraic expression that agrees closely with the numerical results. The hopping keeps the mean acoustic pressure stable throughout migration and markedly accelerates the migration of large, high-impedance-contrast droplets, extending acoustofluidic migration and sorting to droplets that single-frequency actuation cannot handle effectively.

Although these results have broad implications for acoustofluidic droplet manipulation, the present study is restricted to positive-contrast droplets in a two-dimensional channel. Extending the framework to negative-contrast droplets, which migrate toward the antinode, and to three-dimensional effects, such as the channel depth and the full droplet geometry is left to future work.
\begin{acknowledgments}
This work is supported by the Department of Science \& Technology -- Fund for Improvement of Science \& Technology Infrastructure (DST-FIST) via Grant No.~SR/FST/ET-I/2021/815.
\end{acknowledgments}

\section*{Data Availability}
The data that support the findings of this study were generated with an in-house solver implemented in Python and are available from the corresponding author upon reasonable request.
\appendix
\section{Validation of the numerical solver}\label{app:validation}
\begin{figure*}[t]
    \centering
    \includegraphics[width=1\linewidth]{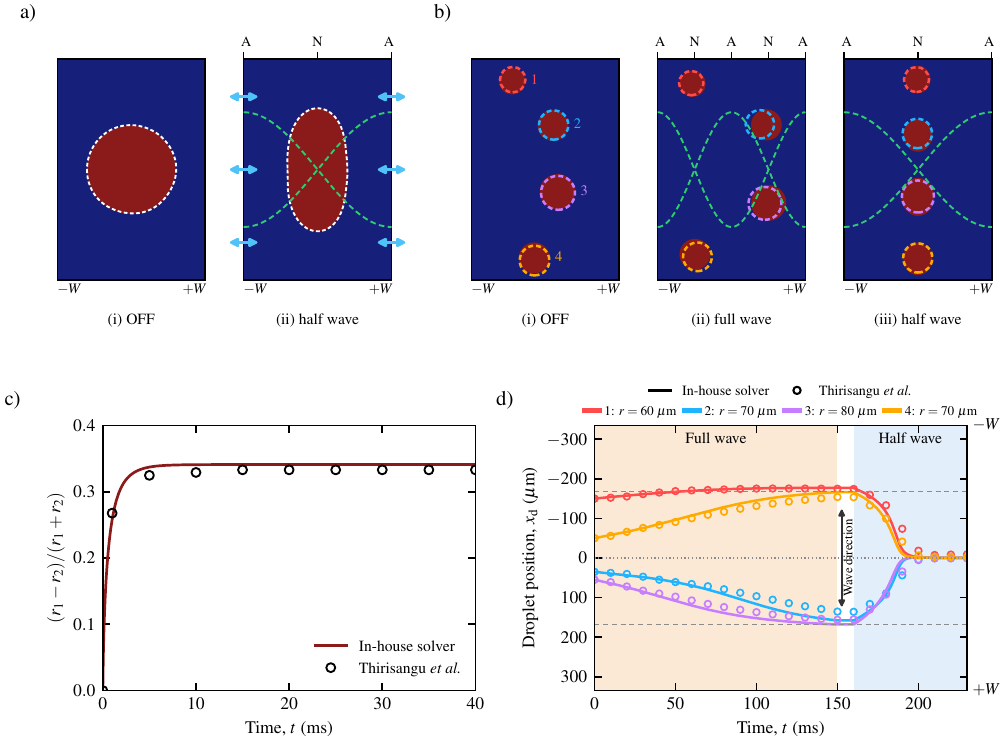}
    \caption{\label{fig:validation}Validation of the in-house solver against the framework of Thirisangu et al.~\cite{10.1063/5.0266640}. (a) Droplet of initial radius $r=200~\mu\mathrm{m}$ (i) without actuation and (ii) at steady state in a half wave ($f=1.058~\mathrm{MHz}$, $a=3~\mathrm{nm}$); blue arrows indicate the actuated side walls. (b) Four droplets (1--4, $r=60$--$80~\mu\mathrm{m}$) (i) at release, and their positions (ii) at the end of a full wave ($f=2.05~\mathrm{MHz}$) and (iii) at the end of a subsequent half wave ($f=1.05~\mathrm{MHz}$), both at $a=2.1~\mathrm{nm}$. Filled shapes: in-house solver; dashed lines: droplet outlines of Thirisangu et al., coloured by droplet in (b). Green dashed lines show the acoustic pressure profile, A and N mark the pressure antinodes and nodes, and $\pm W$ mark the side walls. (c) Deformation ratio $(r_1-r_2)/(r_1+r_2)$ for case (a); line: inhouse solver, symbols: finest-mesh results of Ref.~\cite{10.1063/5.0266640}. (d) Droplet position $x_{\mathrm{d}}$ of droplets 1--4 in case (b), in the colours of (b); lines: in-house solver, symbols: Thirisangu et al. Dashed and dotted horizontal lines mark the nodes of the full and half wave, and the vertical arrow indicates the direction of the standing wave.}
\end{figure*}
The in-house solver implimented by python code was validated against the bidirectional coupling framework of Thirisangu et al.~\cite{10.1063/5.0266640} by reproducing two of their cases, both with water droplets in mineral oil ($\sigma=5.2~\mathrm{mN/m}$) in a channel of width $2W=670~\mu\mathrm{m}$ and height $1000~\mu\mathrm{m}$, with identical fluid properties, actuation and acoustic boundary conditions (Fig.~\ref{fig:validation}). In case (a), a droplet ($r=200~\mu\mathrm{m}$) at the node of a half wave ($f=1.058~\mathrm{MHz}$, $a=3~\mathrm{nm}$) deforms into a prolate shape elongated along $y$ [Fig.~\ref{fig:validation}(a)]. The deformation ratio follows the reference throughout the transient and differs by 2.4\% at steady state [Fig.~\ref{fig:validation}(c)], while the major and minor axes of the prolate droplet differ by less than 1\% and the pressure amplitude by 0.5\%.

In case (b), four droplets ($r=60$--$80~\mu\mathrm{m}$) migrate under a full wave ($f=2.05~\mathrm{MHz}$) and a subsequent half wave ($f=1.05~\mathrm{MHz}$), both at $a=2.1~\mathrm{nm}$, simulated over the full channel [Fig.~\ref{fig:validation}(b)]. All droplets follow the reference paths to the same nodes [Fig.~\ref{fig:validation}(d)]. The largest deviation occurs for droplet 2, released near the central antinode, which travels the longest distance through the region of weak radiation force. In this weak-force region, small differences between the two models have a proportionally larger effect: the pressure amplitude of the present solver is 3\% higher, whereas the diffuse interface of the reference phase-field model slightly retards the droplet. Together, these differences shift droplet 2 by up to $30~\mu\mathrm{m}$ at the end of the full wave. At the end of the half wave, all droplets lie at the node within $6~\mu\mathrm{m}$ of the reference positions, with a pressure amplitude 7.5\% higher than the reference. These two cases cover the droplet deformation and migration considered in the present study.
\section{Grid convergence study}\label{app}
\begin{figure*}[b]
    \centering
    \includegraphics[width=1\linewidth]{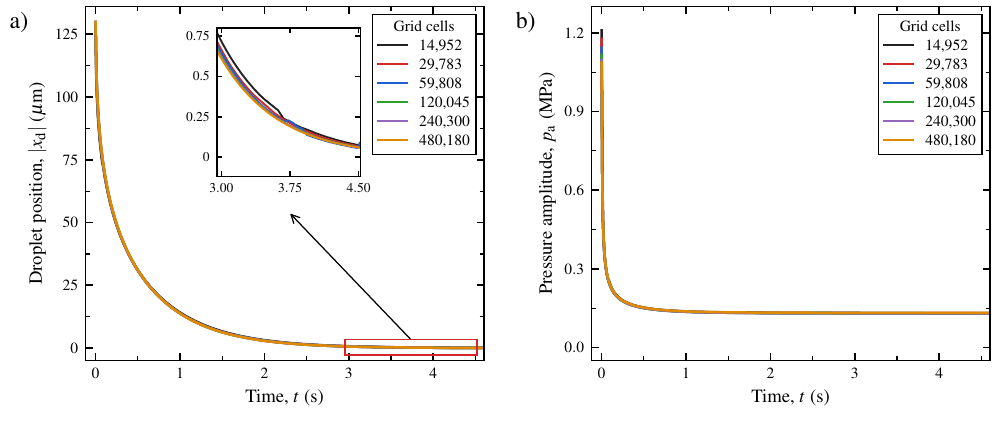}
    \caption{\label{fig24}Grid independence study for the large high-contrast droplet ($\Delta \hat Z$ = 0.639, $r=56~\mathrm{\mu m}$), driven at a fundamental frequency of $f_{01} = 1.3846~\mathrm{MHz}$ and a constant wall amplitude of $a = 6 ~\mathrm{nm}$. (a) Time evolution of droplet subjected to acoustic radiation force. (b) Acoustic pressure amplitude during droplet migration. The legend indicates the number of grid cells used for the numerical study.  }
\end{figure*}
Figure~\ref{fig24} shows the grid-convergence study for the large high-contrast droplet ($\Delta\hat{Z}=0.639$,
$r=56~\mu\mathrm{m}$), placed $130~\mu\mathrm{m}$ from the node and driven at $f_{01}=1.3846~\mathrm{MHz}$ with
$a=6~\mathrm{nm}$. Six grids, from 14\,952 to 480\,180 cells ($h=1.42$--$0.25~\mu\mathrm{m}$), were tested with the
interface thickness set to $\varepsilon_{pf}=2h$. The droplet position, $|x_{\mathrm{d}}|$, and the pressure amplitude,
$p_{\mathrm{a}}$, were used to judge convergence, and each grid was compared with the finest grid over the full
simulated time.

In Fig.~\ref{fig24}(a), the droplet moves steadily toward the node on every grid. As the grid is refined, the difference
from the finest grid drops from $2.4\%$ (14\,952 cells) to $1.8\%$, $1.1\%$, $0.6\%$, and $0.25\%$ (240\,300 cells), and the
position never differs by more than $0.36~\mu\mathrm{m}$. Most of this difference appears in the first milliseconds, where the
coarse grids cannot fully resolve the interface. The inset shows the last stage of the motion ($3$--$4.5~\mathrm{s}$),
where all grids reach the node ($|x_{\mathrm{d}}|\approx0$). In Fig.~\ref{fig24}(b), the pressure amplitude changes less
with the grid, with the difference falling from $2.4\%$ to $1.1\%$. The 240\,300-cell grid ($1068\times225$ cells in the half channel, $h=0.356~\mu\mathrm{m}$, about 157 cells across the
droplet radius) was therefore adopted for all simulations. It gives nearly the same results as the finest grid at about
half the computational cost.

\nocite{*}
\bibliography{aipsamp.bib}

\end{document}